\documentclass[conference]{IEEEtran}
\IEEEoverridecommandlockouts

\makeatletter
\newcommand{\linebreakand}{%
  \end{@IEEEauthorhalign}
  \hfill\mbox{}\par
  \mbox{}\hfill\begin{@IEEEauthorhalign}
}
\makeatother

\usepackage{cite}
\usepackage{amsmath,amssymb,amsfonts}
\usepackage{algorithmic}
\usepackage{algorithm}
\usepackage{graphicx}
\usepackage{subcaption}
\usepackage{textcomp}
\usepackage{xcolor}
\usepackage{url}

\def\BibTeX{{\rm B\kern-.05em{\sc i\kern-.025em b}\kern-.08em
    T\kern-.1667em\lower.7ex\hbox{E}\kern-.125emX}}
\begin{document}
 
\title{ASHE: Asynchronous Stage-owned Heterogeneous Elastic-averaging for Pipeline-Parallel Training} 

\author{
\IEEEauthorblockN{Hamin Jung\IEEEauthorrefmark{2}, Sookwang Lee\IEEEauthorrefmark{2}, Shinyoung Ahn\IEEEauthorrefmark{1}}
\IEEEauthorblockA{\textit{ETRI}\\
\textit{Networked AI Computing Research Section}\\
\makebox[0.47\textwidth][c]{Daejeon, South Korea} \\
\{jhm3382, 2sookwang, syahn\}@etri.re.kr}
\and
\IEEEauthorblockN{Seoyoung Jeong}
\IEEEauthorblockA{\textit{Ajou University}\\
\textit{Department of Software and Computer Engineering}\\
\makebox[0.47\textwidth][c]{Suwon, South Korea} \\
jnalgae@ajou.ac.kr}
\linebreakand
\IEEEauthorblockN{Hyeonseong Choi, Jaehyun Lee}
\IEEEauthorblockA{\textit{MangoBoost}\\
\textit{System Software Group}\\
\makebox[0.47\textwidth][c]{Seoul, South Korea} \\
\{hyeonseong.choi, jaehyun.lee\}@mangoboost.io}
\and
\IEEEauthorblockN{Kangho Kim}
\IEEEauthorblockA{\textit{ETRI}\\
\textit{AI Research Laboratory}\\
\makebox[0.47\textwidth][c]{Daejeon, South Korea} \\
khk@etri.re.kr}
\thanks{\IEEEauthorrefmark{2}These authors contributed equally to this work.}
\thanks{\IEEEauthorrefmark{1}Corresponding author: Shinyoung Ahn (syahn@etri.re.kr).}
}

\AddToHookNext{shipout/foreground}{%
  \put(\dimexpr1in+\oddsidemargin\relax,\dimexpr56bp-\paperheight\relax){%
    \parbox[t]{\textwidth}{\normalfont\fontsize{8}{9.5}\selectfont\raggedright
\textcopyright{} 2026 IEEE. Personal use of this material is permitted. Permission from IEEE
must be obtained for all other uses, in any current or future media, including
reprinting/republishing this material for advertising or promotional purposes, creating new
collective works, for resale or redistribution to servers or lists, or reuse of any
copyrighted component of this work in other works.\par}}%
}
\maketitle

\begin{abstract}
The clusters that train large models are rarely uniform: assembled incrementally,
they mix GPU generations, per-node GPU counts, and interconnects --- a heterogeneity
that is structural, not transient. Asynchronous elastic-averaging systems tolerate such
heterogeneity for data-parallel training, but they assume every worker holds a
complete model replica, an assumption that pipeline parallelism---the standard
recourse once a model exceeds a single accelerator---breaks. Mainstream pipeline frameworks instead
fix the parallel topology job-wide and synchronize at a per-step global barrier, so a
heterogeneous mix either cannot be expressed as a single job or stalls its faster
groups behind the slowest one. We present ASHE, which lowers the unit of elastic
averaging from the whole replica to the pipeline-stage components a rank owns. ASHE
derives these components from the declared placements and keeps them in a shared
parameter store that every rank reaches over RDMA. Each rank elastic-averages the stage
slices it owns on a background thread, with no barrier between groups, so pipeline
groups of different widths and packings train one model asynchronously. In our evaluation, ASHE trains on the
whole of a heterogeneous cluster where the mainstream framework's best configuration
uses 24 of the 32 GPUs,
sustains $1.5$--$1.9\times$ the throughput of the best-performing distributed training framework
baseline for each model at a matched batch, scales monotonically as groups are added, and,
under an equal time budget, reaches lower training loss than the evaluated
distributed optimization baselines that fit each model size.
\end{abstract}


\section{Introduction}

The computational cost of training deep neural networks has grown faster than
any single machine can absorb, so distributed training is no longer optional for
models at the scale of current language models~\cite{kaplan2020scaling}. The
hardware it runs on, however, is rarely uniform. Clusters are usually assembled
incrementally, so their nodes differ in GPU model, in GPU count per node, and in
interconnect topology~\cite{weng2022mlaas,park2020hetpipe}. Heterogeneity of this
kind is structural, not a transient anomaly to be waited out.

Our prior system EDDIS~\cite{ahn2024efficient} addressed this heterogeneity for
data-parallel training, using asynchronous elastic averaging (HEASGD) over the
SoftMemoryBox (SMB) shared parameter
store~\cite{ahn2018soft,ahn2020softmemorybox,ahn2018shmcaffe}. That design rests on
an assumption that data parallelism satisfies by construction: every worker holds a
complete replica, so workers exchange whole parameter vectors of identical shape.
Models at the scale we now target break this assumption --- with mixed-precision
Adam states, a 13-billion-parameter model exceeds a single accelerator --- and the
standard response, pipeline parallelism, invalidates the very mechanism that
made EDDIS heterogeneity-tolerant.

Pipeline parallelism also sits awkwardly on the mainstream frameworks. Megatron-LM
and ZeRO-style systems~\cite{shoeybi2019megatron,narayanan2021efficient,rajbhandari2020zero}
configure the tensor-, pipeline-, and data-parallel degrees as job-wide constants,
so every data-parallel replica is expected to follow an identical parallel
topology. Nodes with different GPU counts or stage packings therefore cannot be expressed
within a single job: the framework either leaves the surplus
devices idle or reshapes the job around the smallest node. A mixed cluster's
capacity thus goes underused as one job, and the usual recourse is to carve it into
homogeneous islands and run a smaller job on each --- in our evaluation
(Table~\ref{tab:expr}) Megatron-LM's best-performing configuration leaves 8 of the
16 RTX~3090s stranded, training on 24 of the 32 GPUs.

\begin{figure}[t]
  \centering
  \begin{subfigure}{0.49\linewidth}
    \centering
    \includegraphics[width=\linewidth]{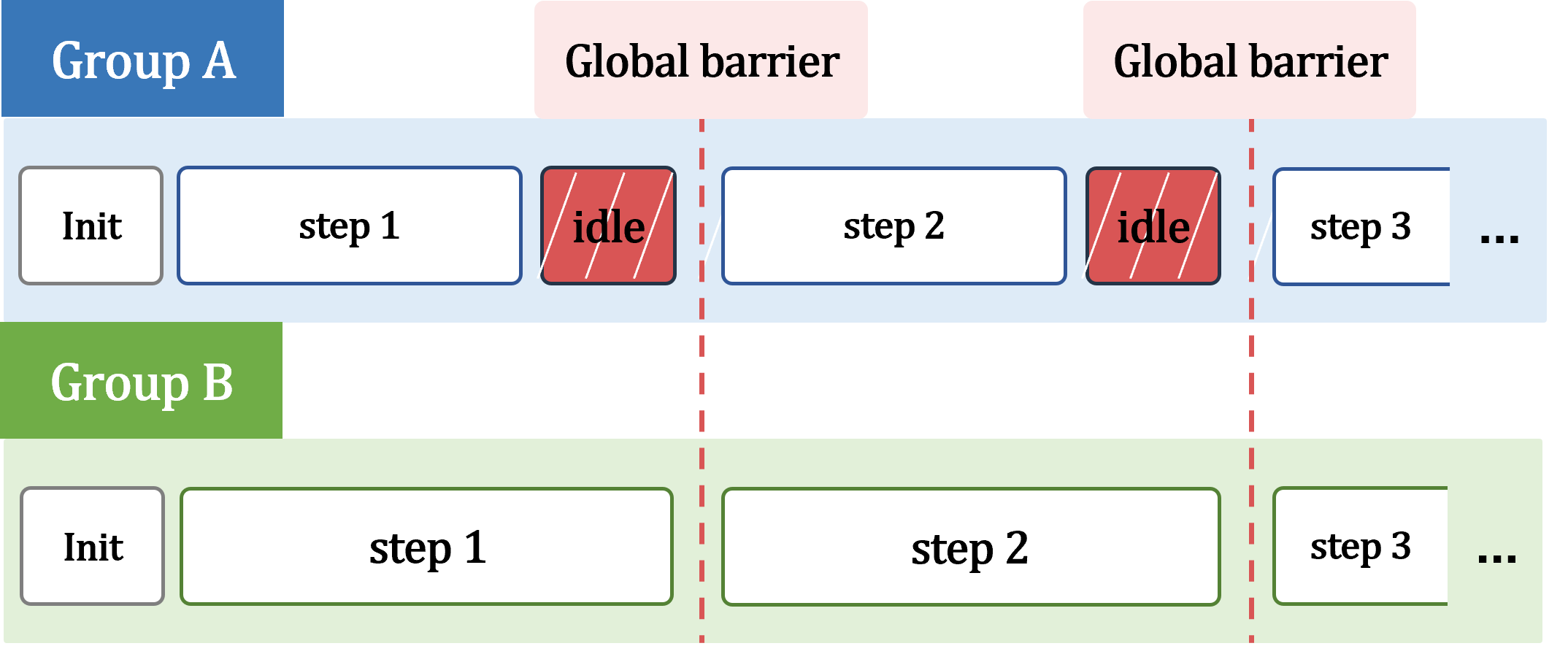}
    \caption{Synchronous (barrier idle).}
    \label{fig:motiv-a}
  \end{subfigure}
  \hfill
  \begin{subfigure}{0.49\linewidth}
    \centering
    \includegraphics[width=\linewidth]{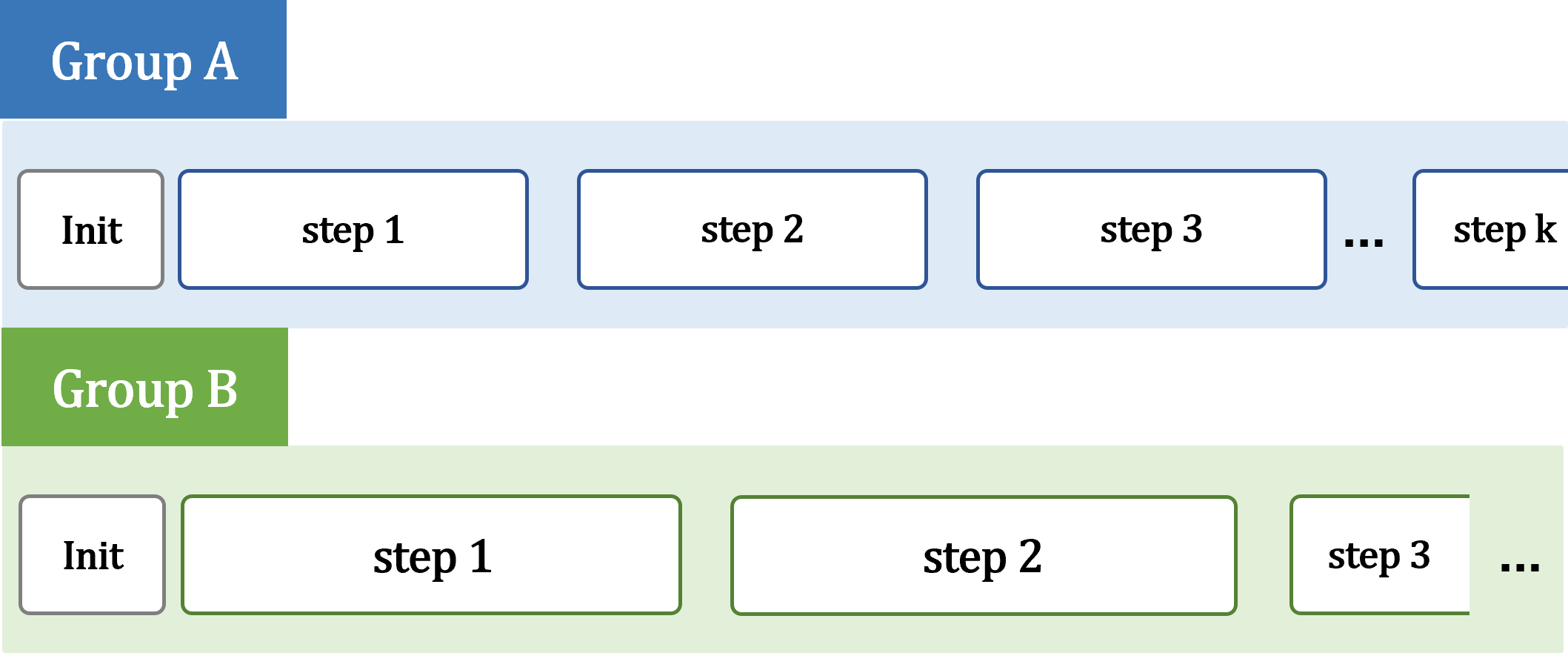}
    \caption{ASHE (no barrier).}
    \label{fig:motiv-b}
  \end{subfigure}
  \caption{Effect of a per-step global barrier on a heterogeneous
  cluster, with a faster Group~A and a slower Group~B.}
  \label{fig:motiv}
\end{figure}

Heterogeneity-aware systems do exist, but they keep cross-replica coordination:
parameters are synchronized either at a global barrier, as in Zorse, Metis, and
HexiScale~\cite{guo2026zorse,um2024metis,yan2026hexiscale}, or, as in
HetPipe~\cite{park2020hetpipe}, under a bounded-staleness relaxation that lets a
group run ahead only within a fixed clock distance. Either way the groups stay
coupled. Under a strict barrier every group but the slowest idles until it clears~(Fig.~\ref{fig:motiv}a),
so the faster a group is, the more of its capacity is wasted; a staleness bound
softens this but still forces the groups to resynchronize once the bound is
reached. The coupling is also fragile: a single transient slowdown --- a
straggler, a network hiccup --- propagates to the whole job rather than staying
local.

Relaxing the global barrier is a natural remedy, and distributed optimization
methods loosen cross-worker coupling to varying degrees: parameter-server designs that decouple workers
entirely~\cite{dean2012large,li2014scaling}, stale synchronous parallelism, which
bounds rather than removes divergence~\cite{ho2013more}, elastic averaging SGD
(EASGD), which couples each worker to a center variable by an elastic
force~\cite{zhang2015deep}, and more recent low-communication schemes in the
DiLoCo family~\cite{douillard2023diloco}. In conventional data-parallel execution, each worker holds a complete
model replica, making parameter correspondence across workers straightforward. With
pipeline parallelism, however, a rank holds stages rather than a complete model, and
ranks in groups of different widths hold different numbers of them, packed
differently. Parameter exchange across such groups therefore requires an explicit
correspondence between differently packed stage ranges. Recent distributed optimization methods aimed at constrained settings
do not close this gap.
AsyncMesh~\cite{ajanthan2026asyncmesh} pipelines within a fixed mesh but exchanges
only a sparse subset of parameters each round --- $5\%$ in its configuration; DeMo
exchanges only compressed momentum components between whole-replica
workers~\cite{peng2026decoupled}; and HeLoCo~\cite{asif2026heloco} adapts
DiLoCo-style local SGD to heterogeneous workers while keeping the whole-model unit.
None of them refreshes every parameter a rank owns at each step, and none lets
pipeline groups of different shapes share one model, whereas ASHE does both.

\begin{figure*}[t]
  \centering
  \includegraphics[width=\textwidth]{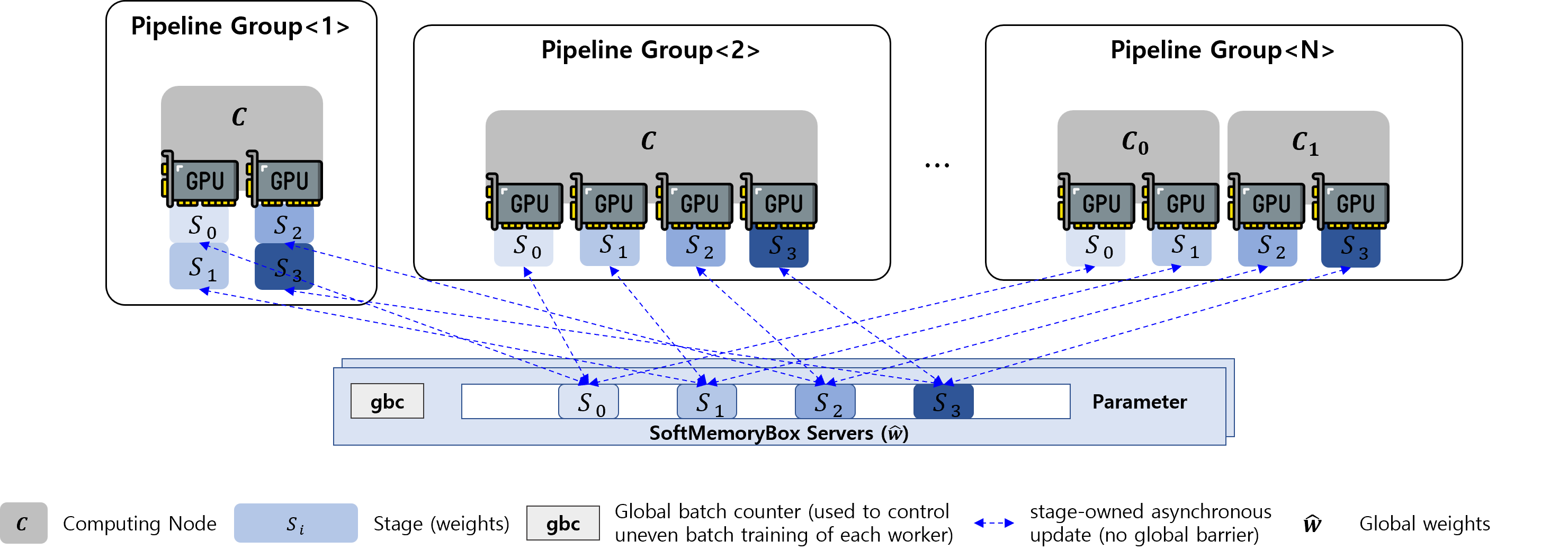}
  \caption{ASHE architecture. $N$ pipeline groups each run a full pipeline whose
  GPUs hold the model's stages $S_i$, but a group may pack those stages onto its
  GPUs differently (here Group~1 packs two stages per GPU, Groups~2 and $N$ one per
  GPU). All groups share a SoftMemoryBox (SMB) parameter store whose global weights
  $\hat{w}$ are laid out by stage (the per-component slices $G_c$ of
  Algorithm~\ref{alg:sowned}); each rank elastic-averages the stages it owns into that
  store asynchronously over RDMA, with no job-wide barrier. \emph{gbc} is the global
  batch counter used for uneven-batch control.}
  \label{fig:arch}
\end{figure*}

ASHE resolves the mismatch by lowering the unit of elastic averaging from the
whole model to the pipeline stages a rank owns. Elastic averaging is
stage-owned: the parameters of a stage are elastically averaged only among the
ranks that hold that stage across pipeline groups, and no barrier couples the
groups, so a pipeline group advances at whatever rate its hardware allows~(Fig.~\ref{fig:motiv}b) and
elastic-averages the stages it owns against a shared global copy in the
RDMA-attached SMB store --- the exchange on a background thread that overlaps the
next pipeline step --- as soon as it finishes its local step. Because elastic averaging is scoped to
shared stages rather than to the whole model, the participating ranks need not
agree on how wide their group is, how its stages are packed onto GPUs, or what
batch size it runs. Heterogeneous placement thus becomes expressible: a declarative
placement map gives each rank a host, a pipeline group, the stages it owns, a batch
size, and a network interface, so an eight-GPU group with one stage per rank and a
four-GPU group with several stages per rank can join the same job without either
being reshaped (Fig.~\ref{fig:arch}). Removing the barrier therefore hides most of
the exchange behind subsequent computation rather than relocating the wait. The exact elastic-averaging unit --- a stage, or the contiguous stage
component a packed rank owns --- is defined in Section~\ref{sec:design}.

We present ASHE, which extends asynchronous elastic averaging from data-parallel
to pipeline-parallel training on heterogeneous clusters. Our contributions are as
follows.

\begin{itemize}
\item \textbf{Barrier-free stage-owned elastic averaging.} ASHE elastically
averages the pipeline stages a rank owns across heterogeneous pipeline
groups, scoped to shared stages rather than to the whole model, and with no barrier
between groups. This lets each group advance at its hardware-dependent rate and is
what carries elastic averaging --- a whole-replica, data-parallel method --- onto
pipeline stages.
\item \textbf{Heterogeneous placement in a single job.} A declarative placement map
lets pipeline groups of different widths --- different GPU counts, stage packings,
and batch sizes --- take part in one training job. ASHE derives the
elastic-averaging units --- stage components --- from the placements themselves, so
the groups never negotiate a common topology or reshape one another.
\item \textbf{Implementation and evaluation.} We implement ASHE on an RDMA-attached
SMB parameter store, restructured around component-scoped shared objects with
stage-indexed slices rather than per-rank whole-model buffers, and evaluate Llama
models from 1B to 13B on a 32-GPU cluster spanning four GPU generations.
\end{itemize}

\section{Background}
\label{sec:background}

Training a model too large for a single device combines two forms of parallelism.
\emph{Pipeline parallelism} (PP) partitions the model into consecutive
stages placed on different devices; a minibatch is divided into microbatches that
flow through the stages in a forward pass and return in a backward pass, so the
devices operate as a pipeline~\cite{huang2019gpipe,narayanan2019pipedream}.
\emph{Data parallelism} (DP) instead replicates the
whole computation, has the replicas process different data, and averages their
parameters so the replicas stay in agreement. Systems that train large language
models compose the two --- pipeline stages within a replica and data parallelism
across replicas~\cite{shoeybi2019megatron,narayanan2021efficient} --- and, in the
standard synchronous form, synchronize parameters at a global barrier once per
optimization step.

\emph{Elastic Averaging SGD} (EASGD)~\cite{zhang2015deep} loosens the coupling
between data-parallel workers to cut their communication and synchronization cost.
Rather than averaging parameters exactly at every step, EASGD maintains a global
\emph{center variable} and lets each worker keep its own local weights: a worker is
pulled toward the center by an elastic force proportional to their difference,
$\rho(w_i - \tilde{x})$ for local weights $w_i$ and center $\tilde{x}$, while the
center is nudged toward the workers. Because a worker exchanges only this elastic
term with the center, and may do so asynchronously through a parameter server
rather than in lockstep, EASGD tolerates workers that advance at different rates
--- the property that makes it attractive on heterogeneous hardware.

Our prior system EDDIS~\cite{ahn2024efficient} applies elastic averaging to
heterogeneous data-parallel training on top of the SoftMemoryBox
(SMB)~\cite{ahn2018soft,ahn2020softmemorybox}, an RDMA-attached
shared-memory framework that exposes a global parameter buffer to every worker. A
worker pushes its local weight difference into SMB and pulls the accumulated global
update from it, so parameter exchange is decoupled from the training loop and
served directly over RDMA~\cite{ahn2018shmcaffe}. EDDIS provides synchronous,
asynchronous, and hybrid execution modes; its hybrid asynchronous elastic-averaging
optimizer (HEASGD) is the mode that removes the straggler penalty of synchronous
data parallelism on unequal GPUs, and it is the starting point this paper extends.
In every one of these modes, however, the unit exchanged through SMB is the whole
model: each worker holds a full replica and elastic-averages the entire parameter vector
--- precisely the assumption that pipeline parallelism breaks.

\section{ASHE Design}
\label{sec:design}

ASHE has three parts. A declarative \emph{placement map} states where every rank
runs and which stages it owns (\S\ref{sec:design:placement}). From these placements
ASHE derives the unit of elastic averaging, the \emph{stage component}
(\S\ref{sec:design:sowned}). A shared store holds one object per component, against
which each rank elastic-averages its slice, with the exchange served by a background
thread (\S\ref{sec:design:smb}); Fig.~\ref{fig:arch} gives the overall picture.

\subsection{Stage components and stage-owned elastic averaging}
\label{sec:design:sowned}
ASHE derives \emph{stage components} from the stage co-location that the placements
induce. Two logical stages are \emph{co-located} when some rank owns both. ASHE
pools this relation over the ranks of every pipeline group and takes its connected
components: two stages land in the same component exactly when a chain of ranks
ties them together. The result is a single partition of the model's stages, and
because it is computed from all placements at once, every group shares the same
partition, however differently each packs those stages onto its GPUs. For example,
a rank owning $S_0$--$S_1$ in one group and a rank owning $S_1$--$S_2$ in another
merge $S_0,S_1,S_2$ into one component. A rank's owned stages are pairwise
co-located by definition, so every rank falls within exactly one component. Indeed,
the connected components are the unique finest partition in which every rank's owned
stages lie in one element --- the smallest unit compatible with every placement.
Each component owns an independent elastic-averaging context --- its
own global-update counter, global weight buffer, difference buffer, and
communicator --- so components elastic-average independently and no barrier couples them.

Elastic averaging is \emph{stage-owned}. After a rank finishes the local step for the
stages it owns, it pushes their weight difference into the component's shared global
copy and pulls back the accumulated global update, coupling its local weights to
that copy by an elastic force in the manner of HEASGD. Because differently packed
groups map the same logical stage to the same region of the shared copy, their
updates for that stage accumulate together without the groups agreeing on a common
rank-to-stage mapping: a rank owning $S_{12}$--$S_{15}$ elastic-averages the whole range
at once, while a rank in another group that owns only $S_{12}$ elastic-averages just that
slice, and both act on the same $S_{12}$ region. This is an asynchronous elastic
accumulation into a shared copy rather than a synchronous average, which is why we
call it stage-owned elastic averaging throughout.
ASHE inherits the HEASGD update path from EDDIS~\cite{ahn2024efficient}.
HEASGD is a variant of EASGD~\cite{zhang2015deep} for heterogeneous data-parallel
training. We evaluate training progress empirically in \S\ref{sec:eval:conv}.

\subsection{Heterogeneous placement}
\label{sec:design:placement}
A \emph{placement map} makes the layout explicit and independent of rank ordering.
It assigns each rank a host, a pipeline group, the set of stages it owns, a local
batch size, and a network interface, and is validated once at startup. Pipeline
groups of different \emph{width} then coexist in one job: they may differ in
pipeline degree and in how many stages each rank owns, packing the same space of
logical stages differently --- an eight-GPU group with one stage per rank alongside
a four-GPU group with several stages per rank. When such packings overlap, the
co-location relation merges the affected stages into a larger shared component.

Two constraints follow. A logical stage must have the same parameter structure and
serialization order in every group, so that its region of the shared copy is well
defined; and the stages a rank owns must be \emph{contiguous} within their
component, since a rank addresses its share of the copy as a single offset and
length. Non-contiguous ownership is outside the current design.

\subsection{Component-scoped SMB and background elastic averaging}
\label{sec:design:smb}
ASHE reorganizes the SMB parameter store from the per-rank, whole-model layout that
data-parallel EDDIS used into one object per stage component --- an \emph{object}
being a keyed, contiguous region of the store that every participating rank can
address over RDMA. A component's SMB object is sized to the whole component but
partitioned internally into
logical-stage slices laid out in stage order; it is thus neither a set of
independent per-stage objects nor an opaque per-component blob, but a
\emph{component-scoped object with stage-indexed slices}. Each rank is given the
offset and length of the contiguous byte range for the stages it owns and touches
only that range, so a rank stages and transfers only its own slice rather than a full
model replica --- which is what keeps a packed rank from allocating the whole
component and running out of memory. The rank's component object is preallocated at startup; the implementation retains
a more general multi-context machinery, but since a rank owns exactly one
component (\S\ref{sec:design:sowned}), a single context is active per rank.
Alongside the weight slices, SMB keeps a shared global batch
counter (\emph{gbc} in Fig.~\ref{fig:arch}): each group advances it atomically in
proportion to its own batch size and reads it back as the job's training progress,
which lets groups running different batch sizes follow one training schedule without
coordinating.

The elastic-averaging exchange runs on a background global-weight-update thread that
overlaps the next pipeline step: a component's difference is pushed and its
accumulated update pulled over RDMA while the training thread computes the following
microbatches.
Overlapping the update this way is what makes removing the barrier eliminate
the wait rather than relocate it.

\section{Implementation}
\label{sec:impl}

\begin{algorithm}[t]
\caption{One ASHE training step and its global weight update (per rank). $\rho$ is
the elastic moving rate (a configured hyperparameter, \S\ref{sec:eval:conv}) and
$N_c$ the number of groups sharing component $c$; $\hat{G}_c$ is the global slice
staged by the previous update and $\bar{w}_c$ the local snapshot from it.}
\label{alg:sowned}
\begin{algorithmic}[1]
\REQUIRE the stage component $c$ this rank owns (its stages are pairwise co-located,
so there is exactly one, \S\ref{sec:design:sowned}), with local weights $w_c$,
snapshot $\bar{w}_c$, staged global slice $\hat{G}_c$, and an SMB global slice $G_c$
\STATE \textit{Main training thread}---every training step:
\STATE pipeline forward/backward over the step's microbatches
\STATE optimizer update on all owned stages, giving $w^{\mathrm{opt}}_c$
\STATE \textbf{if} the previous GWU request is pending, wait \COMMENT{local dependency, not a cross-group barrier}
\STATE $\Delta_c \gets (w^{\mathrm{opt}}_c - \bar{w}_c)/N_c$ \COMMENT{global contribution; owned slice only}
\STATE $w_c \gets w^{\mathrm{opt}}_c + \rho\,(\hat{G}_c - \bar{w}_c)$ \COMMENT{elastic update against the staged slice}
\STATE $\bar{w}_c \gets w_c$;\ publish $(c, \Delta_c)$ and notify the GWU thread
\STATE \textit{Background GWU thread}---per published request, overlapping the next step:
\STATE copy $\Delta_c$ (owned offset/length only) from GPU to host
\STATE accumulate into SMB over RDMA: $G_c \gets G_c + \Delta_c$
\STATE pull the updated $G_c$ and stage it on the GPU as $\hat{G}_c$ for the next update; mark the request complete
\end{algorithmic}
\end{algorithm}

\subsection{Placement compilation and runtime initialization}
ASHE begins from the placement map, reading for each rank its host, pipeline group,
owned logical stages, per-group batch size, and network interface. It then forms
the stage components: it unions the co-location relation --- two stages are related
when some rank owns both --- across every pipeline group and takes the connected
components, so each group's packing decisions are folded into one partition shared
by all groups. A component is identified by the smallest stage id it contains. For
every rank ASHE derives the runtime metadata it needs: the component it belongs to,
the ranks participating in that component, the byte offset of its owned stages
within the component, the number of bytes it owns, and the component's total size.
The per-component communicator built here does not carry parameter updates; it is
used only to share SMB object keys, align the initial weights, and exchange the
sparse-layout metadata. Inter-group parameter exchange itself travels the SMB/RDMA
path, and MPI is confined to control and bootstrap.

\subsection{Component contexts and sparse buffers}
Each component owns an independent context. A context
holds, independently of the others, its component and SMB communicators, a
global-update counter, the SMB global-weight buffer, the weight-difference and
local weight-difference buffers, the sparse offset, owned bytes, and total bytes
describing its slice, and the buffer-allocation, weight-initialization, and
in-flight-update state. The update path, inherited from EDDIS, operates on a single
global state; activating a context loads its state into that global state. The machinery supports multiple contexts per rank,
but a rank owns exactly one component (\S\ref{sec:design:sowned}), so one context is
active per rank in the evaluated design. In SMB, ASHE allocates one full-size object per component whose
storage is arranged as logical-stage-ordered slices; a rank reads and writes only
the offset and length of its own contiguous stage range, never the whole component.
The GPU-side concatenation buffer is likewise bounded to the rank's owned bytes,
which prevents a rank that packs many stages from allocating the entire component on
the GPU and running out of memory. The store is therefore one component-scoped SMB
object with stage-indexed slices --- not one object per stage, and not a per-rank
whole-component buffer.

\subsection{Asynchronous update execution}
The optimizer groups parameters by component (Algorithm~\ref{alg:sowned}). Each training step first performs the
local optimizer update; the rank then activates its component's context --- a rank's
stages are pairwise co-located, so it owns exactly one component
(\S\ref{sec:design:sowned}) --- selecting only that component's local tensors, and
invoking the weight-update routine on them. For each component, that routine
computes the component's contribution to the global copy --- the local weight
progress since the component's previous update, scaled by the number of groups
sharing the component --- applies the
HEASGD elastic update to the local weights against the global slice staged by that
previous update, and hands the contribution to a background global-weight-update
(GWU) thread. Two properties of this rule are deliberate: a group influences the
shared slice in proportion to its update rate --- a faster group pushes its
$1/N_c$-scaled progress more often --- and each contribution carries the same
$1/N_c$ weight regardless of the group's batch size; the aggregation is likewise
independent of $\rho$, which only tempers how strongly the local weights absorb the
shared slice. This weights groups by update rate, not sample count; we rely on
every group drawing IID shards of one corpus, and leave a systematic comparison of
the two weightings --- and non-IID data --- out of scope. The GWU thread copies the owned slice from GPU to host, accumulates it into
the shared object over RDMA, and pulls the updated global slice back to the GPU,
staged for the component's next update. Although an SMB server handles requests on
multiple threads, accumulations into the same shared object are serialized by a
per-object server-side lock, preventing concurrent writes from overwriting
one another's contributions. A GWU
waits for its delta's RDMA write completion and for every segment's accumulation
acknowledgment before issuing the pull; the pulled slice therefore reflects the
caller's own contribution, but it is not an atomic snapshot and may include updates
other groups applied in between. The GWU work
overlaps the subsequent pipeline computation where it can. When ASHE switches to a
context whose previous update has not finished, it waits for that update to
complete; this wait is a local dependency that protects the rank's own buffers from
reuse, not a barrier across the pipeline group. The background GWU thread thus
overlaps the update with subsequent pipeline work whenever the component context
is not immediately reused.

Delta computation and transfer use the same data type as the local
parameters. SMB selects the accumulation routine according to the data type
specified in each request.

\section{Evaluation}
\label{sec:eval}
\subsection{Evaluation methodology}
\label{sec:eval:setup}

\noindent\textbf{Testbed.} All experiments run on our heterogeneous 32-GPU cluster
of four GPU types (Table~\ref{tab:testbed}) spanning six hosts, interconnected by
two 200\,Gb/s HDR Mellanox ConnectX InfiniBand HCAs per pipeline group (400\,Gb/s
aggregate), over
which the SoftMemoryBox (SMB) parameter store is exposed to every rank via RDMA from a
dedicated node. ASHE organizes these GPUs into four pipeline groups, one per GPU
type, and trains data-parallel across them in a single job.

\begin{table}[t]
\centering
\caption{Heterogeneous 32-GPU testbed connected over InfiniBand. ASHE runs the four
GPU types as four data-parallel pipeline groups (G1--G4) in one job. BF16: per-GPU
peak.}
\label{tab:testbed}
\setlength{\tabcolsep}{5pt}%
\footnotesize
\begin{tabular}{l c c c c c}
\hline
\textbf{Group} & \textbf{GPU} & \textbf{Hosts} & \textbf{\#} & \textbf{Mem} & \textbf{TFLOPS}\\
\hline
G1 & H100 (PCIe)  & 1 & 4  & 80\,GB & 756   \\
G2 & RTX PRO 6000 & 1 & 4  & 96\,GB & 503.8 \\
G3 & RTX 6000 Ada & 2 & 8  & 48\,GB & 364   \\
G4 & RTX 3090     & 2 & 16 & 24\,GB & 71    \\
\hline
\textbf{Total} & --- & \textbf{6} & \textbf{32} & --- & ---\\
\hline
\end{tabular}
\end{table}

\noindent\textbf{Models and workloads.} We train Llama-3.2-1B, Llama-3.2-3B,
Llama-2-7B, and Llama-2-13B, each partitioned into 16 pipeline stages. The throughput
and scaling experiments (\S\ref{sec:eval:e2e},~\S\ref{sec:eval:scaling}) use
Megatron's mock dataset at sequence length~256, which isolates system throughput from
the input pipeline. The convergence experiments (\S\ref{sec:eval:conv}) instead train the models from
scratch on FineWeb sample-10BT, where the training loss serves as the measure of
optimization progress;
ASHE, DeMo, and DiLoCo draw from a fixed subset of it --- for the 1B runs,
340{,}000 sequences of 512 tokens ($\approx$174M tokens) --- which a system
revisits more often the more tokens it processes within the time budget. A step's global batch
is the sum of the per-group batches assigned by the placement map
(\S\ref{sec:design:placement}); the throughput and scaling runs assign each group the
largest batch it can hold, and every system is measured at the same global batch (in
tokens). The resulting global batches are $73.7$k, $53.2$k, $57.3$k, and $24.6$k
tokens (288, 208, 224, and 96 sequences) for the 1B, 3B, 7B, and 13B models,
respectively.

\noindent\textbf{Baselines.} We compare against two families, each used for a different
objective.
\begin{itemize}
\item \emph{Distributed training frameworks} (per-step global barrier; used for the expressibility
(Table~\ref{tab:expr}) and throughput/scaling comparisons,
\S\ref{sec:eval:e2e}--\ref{sec:eval:scaling}):
\textbf{Megatron-LM}~\cite{shoeybi2019megatron}, the mainstream 3D-parallel system
with job-wide uniform parallel degrees; and the Zorse
implementation~\cite{guo2026zorse} under two graph-partitioning strategies its
codebase provides, \textbf{spectral clustering} and \textbf{METIS}~\cite{karypis1998fast,pymetis} ---
the METIS graph partitioner, not the Metis planner of~\cite{um2024metis}. The
min-$k$-cut planner the Zorse paper proposes, fed with its measured link bandwidths,
cut this testbed into groups on which training made no progress, so we report the
two strategies that run.
\item \emph{Distributed optimization methods} (used for the training-progress
comparison, \S\ref{sec:eval:conv}):
\textbf{AsyncMesh}~\cite{ajanthan2026asyncmesh}, which optimizes data and pipeline
parallelism fully asynchronously with a sparse EMA exchange;
\textbf{DiLoCo}~\cite{douillard2023diloco}, which periodically aggregates local
updates at synchronized outer steps and applies a Nesterov outer optimizer,
run via the OpenDiLoCo
implementation~\cite{jaghouar2024opendiloco} with six workers, one per node; and
\textbf{DeMo}~\cite{peng2026decoupled}, which decouples local momentum states and synchronizes compressed
momentum components to cut inter-accelerator communication.
\end{itemize}

\noindent\textbf{Default configuration.} Unless stated otherwise, runs use bf16
mixed precision; ASHE and the distributed training framework baselines optimize with AdamW, ASHE
coupling it to the shared store through the HEASGD elastic scheme (moving rate
$\rho$, set per experiment, \S\ref{sec:eval:conv}), while the distributed optimization
baselines run their own optimizers as configured there. Per-group microbatch equals the
group's batch split into 16 chunks, and the global batch is reported per
experiment. ASHE applies the
elastic-averaging update on a background global-weight-update (GWU) thread; its SMB
buffer holds one stage component's parameters in bf16 --- for the 13B model the four
components span $5.1$--$7.9$\,GB each --- while a rank exchanges only its owned
slice ($1.3$--$2.2$\,GB for a single-stage rank, up to $7.9$\,GB for a rank packing
four stages; \S\ref{sec:design:smb}). The communicated delta buffers also use BF16.
SMB's AVX accumulation uses FP32 intermediates and rounds each result back to BF16. ASHE's convergence runs use learning rate $3{\times}10^{-4}$
with a cosine schedule and $3\%$ warmup, weight decay $0.1$, and $\beta=(0.9,0.95)$.
The system is built on PyTorch~2.8 (CUDA~12.9, NCCL~2.27.3); the distributed training framework baselines use
Megatron-LM and the Zorse codebase.

\begin{figure*}[t]
  \centering
  \begin{subfigure}{0.245\textwidth}
    \centering
    \includegraphics[width=\linewidth]{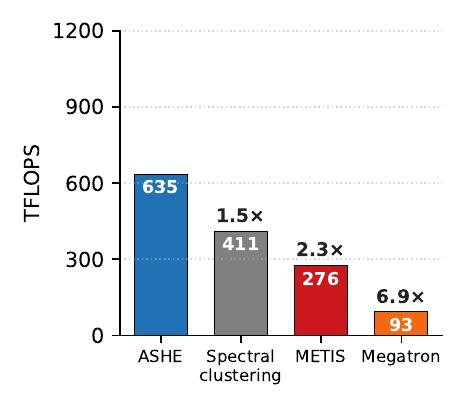}
    \caption{Llama-3.2-1B}
    \label{fig:tput-1b}
  \end{subfigure}
  \hfill
  \begin{subfigure}{0.245\textwidth}
    \centering
    \includegraphics[width=\linewidth]{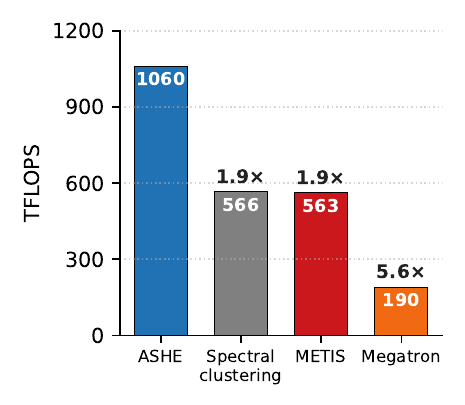}
    \caption{Llama-3.2-3B}
    \label{fig:tput-3b}
  \end{subfigure}
  \hfill
  \begin{subfigure}{0.245\textwidth}
    \centering
    \includegraphics[width=\linewidth]{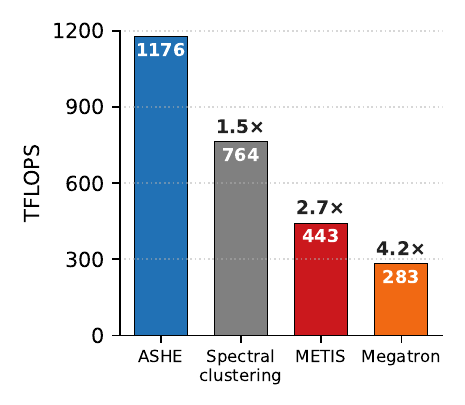}
    \caption{Llama-2-7B}
    \label{fig:tput-7b}
  \end{subfigure}
  \hfill
  \begin{subfigure}{0.245\textwidth}
    \centering
    \includegraphics[width=\linewidth]{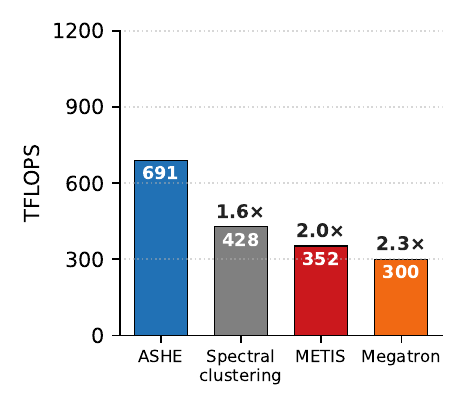}
    \caption{Llama-2-13B}
    \label{fig:tput-13b}
  \end{subfigure}
  \caption{Training throughput (model TFLOPS) of ASHE and the distributed training framework baselines across model
  sizes on our heterogeneous 32-GPU cluster, at a matched global batch per model ---
  the sum of the per-group maximum batches (in tokens); higher is better. The value inside each bar is TFLOPS; the number above each
  baseline bar is ASHE's speedup over that baseline. Spectral clustering and METIS are
  two partitioning strategies, both run on the Zorse implementation.
  Sequence length: 256 tokens (mock data).}
  \label{fig:throughput}
\end{figure*}

\begin{figure*}[t]
  \centering
  \begin{subfigure}{0.245\textwidth}
    \centering\includegraphics[width=\linewidth]{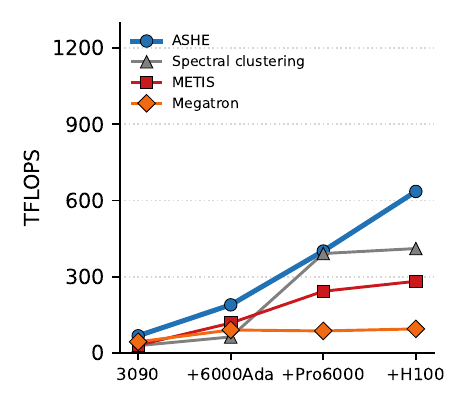}
    \caption{Llama-3.2-1B}\label{fig:scale-1b}
  \end{subfigure}\hfill
  \begin{subfigure}{0.245\textwidth}
    \centering\includegraphics[width=\linewidth]{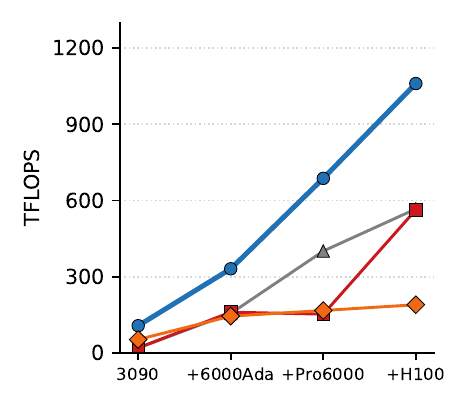}
    \caption{Llama-3.2-3B}\label{fig:scale-3b}
  \end{subfigure}\hfill
  \begin{subfigure}{0.245\textwidth}
    \centering\includegraphics[width=\linewidth]{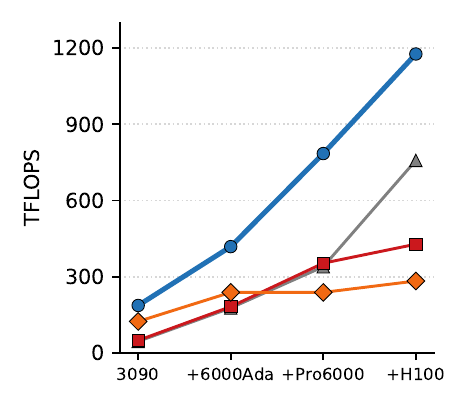}
    \caption{Llama-2-7B}\label{fig:scale-7b}
  \end{subfigure}\hfill
  \begin{subfigure}{0.245\textwidth}
    \centering\includegraphics[width=\linewidth]{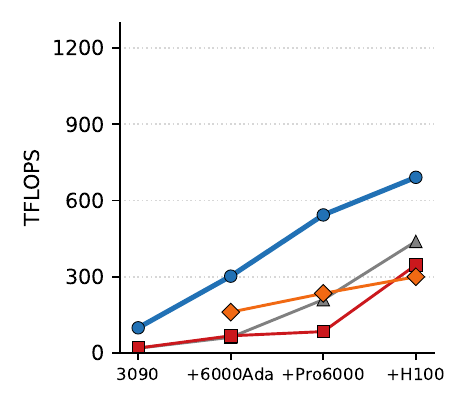}
    \caption{Llama-2-13B}\label{fig:scale-13b}
  \end{subfigure}
  \caption{Scaling: model TFLOPS as GPU groups are added --- each point a separately
  configured job --- from slowest to
  fastest (RTX~3090$\times$16 $\to$ $+$RTX~6000~Ada$\times$8 $\to$ $+$RTX~PRO~6000$\times$4
  $\to$ $+$H100$\times$4). GPU counts denote the available GPU pool at each
  point; the number of GPUs actually used depends on each system's configuration.
  ASHE scales monotonically and leads at every point, while the
  distributed training framework baselines scale weakly. Spectral clustering and METIS both run on the
  Zorse implementation.}
  \label{fig:scaling}
\end{figure*}

\begin{table}[t]
\centering
\caption{GPU coverage of each system's best-performing single-job configuration on
the 32-GPU heterogeneous cluster. Heterogeneity-aware
systems place the whole cluster in one job; the mainstream framework's uniform
data-parallel degree strands 8 GPUs under its best node-aligned mapping.}
\label{tab:expr}
\setlength{\tabcolsep}{6pt}%
\footnotesize
\begin{tabular}{l c c l}
\hline
\textbf{System} & \textbf{GPUs} & \textbf{Cluster} & \textbf{Idle}\\
\hline
ASHE                     & 32 & 100\% & ---\\
Zorse (spectral / METIS) & 32 & 100\% & ---\\
Megatron-LM              & 24 & 75\%  & 8$\times$ RTX~3090\\
\hline
\end{tabular}
\end{table}

\subsection{Throughput vs.\ distributed training frameworks}
\label{sec:eval:e2e}
We report training throughput as \emph{model TFLOPS} --- the model's
forward-and-backward FLOPs per second (recomputation excluded).
Fig.~\ref{fig:throughput} breaks the comparison out by model size. On
Llama-3.2-1B (Fig.~\ref{fig:tput-1b}) ASHE sustains $635$~TFLOPS ---
$1.5\times$/$2.3\times$ the Zorse spectral-clustering/METIS configurations and
$6.9\times$ Megatron-LM. The margin is widest on Llama-3.2-3B
(Fig.~\ref{fig:tput-3b}), where ASHE reaches $1060$~TFLOPS
($1.9\times$/$1.9\times$/$5.6\times$). On the larger Llama-2-7B
(Fig.~\ref{fig:tput-7b}) ASHE peaks in absolute terms at $1176$~TFLOPS
($1.5\times$/$2.7\times$/$4.2\times$), and on Llama-2-13B (Fig.~\ref{fig:tput-13b})
it reaches $691$~TFLOPS ($1.6\times$/$2.0\times$/$2.3\times$). ASHE is the fastest
system in every panel, and its lead over Megatron-LM is largest on the small models
and narrows as the model grows. Repeated runs of the distributed training framework baseline configurations move
their throughput by a coefficient of variation of $1.4$--$4.2\%$, an order of
magnitude below the smallest gap we report.

The 1B runs in Figs.~\ref{fig:tput-1b} and~\ref{fig:conv-tokens}
use the same per-group batches ($96/96/64/32$ sequences in G1--G4), but sequence
lengths of $256$ and $512$, respectively. The $3.5$-hour training-progress run
averages approximately $341$ samples/s, about $11\%$ below the throughput run's
$381.3$ samples/s, while processing twice as many tokens per sequence. This is
consistent with amortizing per-step pipeline and communication overhead over more
tokens.

This ordering follows from how the systems coordinate their groups. On the
straggler-heavy heterogeneous mix ASHE lets each pipeline group advance at its own
rate and elastic-averages asynchronously, so a fast group does not wait for the
slowest at a cross-group barrier; the synchronous partitioners --- spectral clustering and METIS on the
Zorse implementation --- instead couple every group at a per-step barrier. The
barrier's own contribution is isolated in \S\ref{sec:eval:ablation}: toggling it
within ASHE costs $+28.5\%$ at 13B, and that cost rises steeply once the per-group
batches are no longer balanced --- the regime a synchronous plan must avoid by
construction. With balanced batches, though, the barrier alone explains only
$0.9$--$28.5\%$; the rest of the margin comes from the topology the placement map
admits --- type-local pipeline groups, each at its own batch --- run free of
cross-group coordination.
Megatron-LM runs across the heterogeneous types under the standard
mapping that keeps data parallelism within a node and pipelines across nodes. Its
data-parallel degree is a job-wide constant, and four of our six nodes hold only
four GPUs, so every node runs a degree of four --- stranding four of the eight GPUs
on each RTX~3090 node, 24 of the 32 in total (Table~\ref{tab:expr}). Configurations
that span all 32 GPUs exist but fare worse: on the 3090 group alone, growing
Megatron from 8 to 16 GPUs lowers its throughput ($25$ to $16$ samples/s at its best
degrees). Its bars thus reflect that partial use of the cluster as much as a raw
speed gap.

Absolute throughput is lower at 13B than at 7B for every system that spans the full
cluster. The larger model leaves less memory for activations, so the 13B rows run at
a much smaller global batch ($24.6$k vs.\ $57.3$k tokens); with less compute per
optimization step, pipeline occupancy falls and per-step overhead dominates. This
affects every system that spans the full cluster --- ASHE and both Zorse partitioners
--- and ASHE remains the fastest at 13B ($691$~TFLOPS). Megatron-LM, which trains on
24 GPUs (8 RTX~3090s left idle) rather than the full 32, does not follow this trend.

\subsection{Barrier ablation}
\label{sec:eval:ablation}
To isolate the barrier's own share of these margins, we take a single four-group ASHE
deployment --- same SMB store, same placement map --- and toggle only the per-step
cross-group barrier under two batch assignments, measuring throughput over the stable
window of the first epoch (Table~\ref{tab:ablation}). In the \emph{balanced}
assignment each group runs its own maximum batch --- the batch assignment of
\S\ref{sec:eval:setup}: since the faster GPUs in our testbed also hold the larger
batches, the per-group batches roughly track group speed. Even so, the barrier is not
free: removing it gains $+0.9$--$+8.7\%$ across 1B--7B, and $+28.5\%$ at 13B, the
model that already runs at the smallest per-step batch (\S\ref{sec:eval:e2e}). In the
\emph{uniform} assignment every group runs the same batch, the largest all groups can
hold: the fast groups finish early and idle at the barrier, and its cost rises
sharply, to $+44.8\%$ on 1B and $+22.0\%$ on 3B (at 13B the balanced batches,
$16/32/16/32$, already sit close to the uniform $16$, so the two regimes nearly
coincide). A synchronous plan is therefore only as efficient as the balance it can
engineer, whereas asynchronous execution pays no coordination cost for the
imbalance. These gains are the barrier's marginal contribution alone; the full
margins of Fig.~\ref{fig:throughput} additionally reflect what each system can
express on this cluster (Table~\ref{tab:expr}) and how it arranges the parallelism
--- the distributed training framework baselines run data parallelism within a node and pipeline stages across
nodes, whereas ASHE inverts this: each pipeline runs within a group, and the groups
are coupled only by asynchronous elastic averaging.

\begin{table}[t]
\centering
\caption{Throughput gain from removing the per-step cross-group barrier in one ASHE
deployment, everything else fixed. \emph{Balanced}: each group at its own maximum
batch (the batch assignment of \S\ref{sec:eval:setup}). \emph{Uniform}: the same
batch on every group.}
\label{tab:ablation}
\setlength{\tabcolsep}{6pt}%
\footnotesize
\begin{tabular}{l c c}
\hline
\textbf{Model} & \textbf{Balanced batch} & \textbf{Uniform batch}\\
\hline
Llama-3.2-1B & $+8.7\%$  & $+44.8\%$\\
Llama-3.2-3B & $+0.9\%$  & $+22.0\%$\\
Llama-2-7B   & $+7.3\%$  & $+14.0\%$\\
Llama-2-13B  & $+28.5\%$ & $+27.8\%$\\
\hline
\end{tabular}
\end{table}

\begin{figure*}[t]
  \centering
  \begin{subfigure}{0.245\textwidth}
    \centering\includegraphics[width=\linewidth]{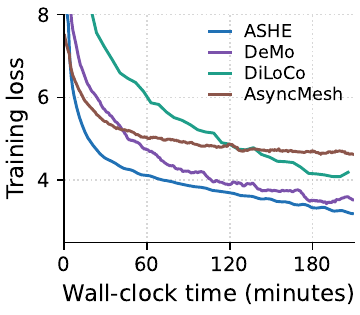}
    \caption{Llama-3.2-1B}\label{fig:conv-1b}
  \end{subfigure}\hfill
  \begin{subfigure}{0.245\textwidth}
    \centering\includegraphics[width=\linewidth]{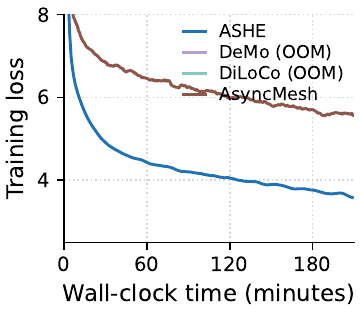}
    \caption{Llama-3.2-3B}\label{fig:conv-3b}
  \end{subfigure}\hfill
  \begin{subfigure}{0.245\textwidth}
    \centering\includegraphics[width=\linewidth]{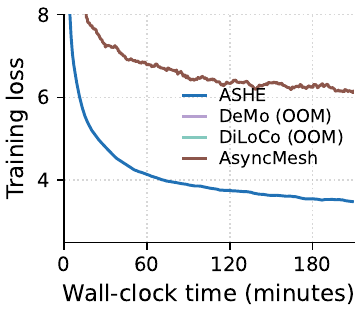}
    \caption{Llama-2-7B}\label{fig:conv-7b}
  \end{subfigure}\hfill
  \begin{subfigure}{0.245\textwidth}
    \centering\includegraphics[width=\linewidth]{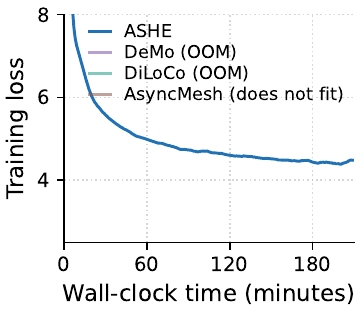}
    \caption{Llama-2-13B}\label{fig:conv-13b}
  \end{subfigure}
  \caption{Training loss against wall-clock time: each system's tuned
  configuration over the same $3.5$-hour budget on the full 32-GPU cluster, per model
  size (trained from scratch on FineWeb, \S\ref{sec:eval:setup}). ASHE's curve is the
  batch-weighted average of its four groups' training losses; the distributed optimization baselines report
  their workers' training loss.}
  \label{fig:conv}
\end{figure*}

\begin{figure}[t]
  \centering
  \includegraphics[width=0.9\linewidth]{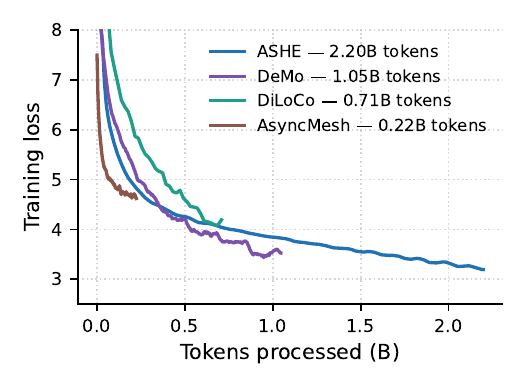}
  \caption{Sample efficiency at 1B: the same runs as Fig.~\ref{fig:conv-1b} plotted
  against tokens processed; the legend gives each system's total tokens within the
  $3.5$-hour budget.
  Sequence length: 512 tokens (FineWeb).}
  \label{fig:conv-tokens}
\end{figure}

\subsection{Scaling as groups are added}
\label{sec:eval:scaling}
We stress scaling by extending the deployment one GPU type at a time --- each step a
separately configured job --- from the
slowest accelerator to the fastest --- RTX~3090$\times$16, then $+$RTX~6000~Ada$\times$8,
$+$RTX~PRO~6000$\times$4, and $+$H100$\times$4 (16 to 32 GPUs) --- at a matched
per-step batch on the mock dataset, the global batch growing with each added group
(the per-group maxima of \S\ref{sec:eval:setup}), and measure model TFLOPS at each
step (Fig.~\ref{fig:scaling}). ASHE's throughput rises monotonically at every step and for
every model size, and ASHE is the fastest system at every point on every curve:
already ahead on the sixteen slow 3090s alone (e.g., $186.7$ vs.\ $123.8$~TFLOPS for
Megatron-LM on Llama-2-7B) and widening the gap as faster groups are added. Doubling the
GPU count from 16 to 32 by adding the faster accelerators raises ASHE's throughput by
$6.3\times$ (7B) to $9.9\times$ (3B), and on the full cluster ASHE delivers
$1.5$--$1.9\times$ the throughput of the best baseline. Dynamic membership changes
during execution are outside the current design.

The distributed training framework baselines scale far more weakly. Megatron-LM barely moves --- on Llama-3.2-1B it
rises from $43.8$ to only $94.5$~TFLOPS across the same additions ($2.2\times$,
against ASHE's $9.4\times$) --- and the Zorse partitioners (spectral clustering and
METIS) gain almost nothing until the RTX~PRO~6000 and H100 groups are added, never
converting the added hardware into proportional throughput. The difference is
structural: ASHE gives each GPU type its own asynchronous pipeline group, so
each group contributes at its own rate without a cross-group barrier;
a synchronous planner must instead fold every device
into one balanced, barrier-coupled schedule in which the slowest members cap the
rate.

The 13B model exposes a memory limit as well. On the RTX~3090-only step every device
has only 24~GB. Megatron-LM's parallel degrees are uniform and job-wide, and in the
layout our deployment uses --- data parallelism within a node, pipelines across
nodes, and no tensor parallelism --- splitting the model into equal pipeline stages still leaves each
device holding more than 24~GB of parameters, gradients, and optimizer state, so Megatron
does not fit Llama-2-13B on the sixteen 3090s in our runs; its 13B curve has no
3090-only point (Fig.~\ref{fig:scale-13b}). The Zorse partitioners fit the same model
with uneven, memory-aware stage assignment and a ZeRO-2-style pipeline schedule that
shards optimizer and gradient state, keeping each device within budget; ASHE, built on
the same sharded execution, fits it as well. Component granularity, too, depends on
the declared placements: components merge wherever stage boundaries disagree ---
in the worst case into one whole-model component --- and a rank cannot own
non-contiguous stages; producing well-aligned placements is a planner's job, which
ASHE takes as given.

\subsection{Training progress vs.\ distributed optimization methods}
\label{sec:eval:conv}
\noindent\textbf{Setup.} Every system trains the from-scratch workload of
\S\ref{sec:eval:setup} on the full cluster under the same $3.5$-hour budget, in its
own best configuration, each with its own recommended optimizer. ASHE runs its four pipeline groups with the per-group batches
of the placement map and moving rate $\rho=10^{-3}$. DeMo runs pure
data parallelism over all 32 GPUs --- every GPU holding a full, unsharded replica ---
with its momentum-compressed exchange (top-$k$ 32, chunk 64, decay 0.999) at a global
batch of 768 sequences. DiLoCo, via the OpenDiLoCo implementation, runs six workers,
one per node, each a data-parallel island over that node's GPUs and likewise
unsharded (the implementation wraps the model in FSDP but selects \texttt{NO\_SHARD}
in collaborative mode); the inner AdamW takes $H{=}50$ local steps between outer
Nesterov steps at learning rate $0.7$. AsyncMesh runs its sparse mesh as
DP4$\times$PP8 at batch 72; we report it with four implementation optimizations of
ours --- an NCCL data-parallel group, a partition table exchanged once per epoch in
place of a $384$\,MB per-call mask broadcast, deduplicated mask copies, and
GPU-resident masks --- which leave the algorithm and its hyperparameters untouched
(partition tables verified bit-identical) and raise its throughput from $3{,}249$ to
$17{,}799$ tokens/s. It exchanges a $p{=}0.05$ sparse partition each step (ten-step
application delay, EMA), optimizes with NAdam ($\beta{=}(0.99, 0.999)$), and keeps
its optional DiLoCo-style outer update off. At 3B and 7B (global batches $208$/$224$)
the stock build runs out of memory allocating optimizer and SPARTA state on the
24-GB GPUs; memory-preserving adaptations --- dropping an unused master copy,
shrinking sparse-exchange temporaries, and, at 7B, staging the optimizer's weight
stash in CPU memory --- keep the algorithm intact but cost throughput, so the 7B
numbers are adapted AsyncMesh, not an untouched build.

\noindent\textbf{Results.} On 1B --- the one size every baseline fits
(Fig.~\ref{fig:conv-1b}) --- ASHE takes the lowest training loss within the first
five minutes and holds it for the rest of the budget: it reaches a loss of $4$ in
$72$ minutes, where DeMo takes $107$ and DiLoCo and AsyncMesh never arrive, and it
ends lowest, at $3.23$ to DeMo's $3.58$. DeMo is the strongest baseline at this
scale and the most sample-efficient per token (Fig.~\ref{fig:conv-tokens}). That
strength is confined to this panel, however --- it comes from a pure data-parallel
design in which every GPU holds an unsharded replica, viable only at 1B, where the
model fits every card (Fig.~\ref{fig:conv-3b}).
Fig.~\ref{fig:conv-tokens} replots the same runs against tokens processed. Per
token, the evaluated distributed optimization baselines are more sample-efficient:
AsyncMesh descends fastest over its first hundred million tokens, and DeMo
stays below ASHE at equal token counts. ASHE trades per-token efficiency for volume:
it processes $2.2$B tokens within the budget against DeMo's $1.1$B, DiLoCo's
$0.7$B, and AsyncMesh's $0.2$B, so its curve simply runs farther --- which is what
converts into the wall-clock lead of Fig.~\ref{fig:conv-1b}.

As the model grows, the baselines fall away before the comparison does
(Fig.~\ref{fig:conv-3b}--\ref{fig:conv-13b}): DeMo and DiLoCo, whose workers each
hold an unsharded replica, both run out of memory already at 3B --- the
whole-replica premise of \S\ref{sec:background}, made empirical --- and we did not
obtain a working 13B configuration of AsyncMesh: its DP4$\times$PP8 mesh does not
fit the model. At 13B, among the evaluated implementations and configurations, only
ASHE completed the run. ASHE itself keeps descending at every size, ending the budget at $3.64$
(3B), $3.50$ (7B), and $4.39$ (13B), the largest passing a loss of $5$ within its
first hour. Where AsyncMesh still fits, the gap is wide: its 3B and 7B runs end the
budget at $5.60$ and $6.17$, having processed $40\times$ and $185\times$ fewer
tokens than ASHE at the same sizes (Fig.~\ref{fig:conv-3b}--\ref{fig:conv-7b}); the
7B rate includes the cost of the CPU-staged optimizer state noted in the setup.

\section{Related Work}
\label{sec:related}

\subsection{Parallelism for large-model training}
Large-model training composes data, tensor, and pipeline parallelism. Megatron-LM
established tensor and pipeline parallelism at
scale~\cite{shoeybi2019megatron,narayanan2021efficient}, building on pipeline
schedules such as GPipe~\cite{huang2019gpipe} and
PipeDream~\cite{narayanan2019pipedream}, while ZeRO shards optimizer state to fit
larger models~\cite{rajbhandari2020zero}. Automatic parallelization planners search the configuration space --- Alpa for
homogeneous clusters~\cite{zheng2022alpa}, and heterogeneity-aware planners such as
Metis~\cite{um2024metis} and Zorse~\cite{guo2026zorse} that assign stages and
replicas across mixed GPUs. The parallelization plans generated by
Alpa, Metis, and Zorse retain synchronous training semantics. ASHE instead allows
heterogeneous pipeline groups to advance without a cross-group barrier, coupled by
stage-owned elastic averaging.

\subsection{Heterogeneous-cluster training}
Production clusters increasingly mix GPU generations within a single
job~\cite{weng2022mlaas}, motivating systems that target
heterogeneity directly. Metis~\cite{um2024metis} and
HexiScale~\cite{yan2026hexiscale} plan a heterogeneity-aware partition but still run
it synchronously, and Zorse~\cite{guo2026zorse} likewise partitions the heterogeneous GPUs into groups by
a bandwidth-weighted min-$k$-cut planner and trains
one barrier-coupled schedule over them with ZeRO-2-style sharding.
HetPipe~\cite{park2020hetpipe} combines pipeline
parallelism with data parallelism across heterogeneous \emph{virtual workers} and
relaxes coordination to a wave-synchronous parallel (WSP) staleness bound, and
SDPipe~\cite{miao2023sdpipe} takes a semi-decentralized approach to tolerate
stragglers. These systems relax synchronization only to a bounded degree and
coordinate whole pipeline replicas or virtual workers; none averages at stage
granularity or drops the cross-group barrier entirely.

\subsection{Distributed optimization methods}
Parameter-server designs decouple workers
from a central store~\cite{dean2012large,li2014scaling}, stale-synchronous parallel
bounds the staleness they tolerate~\cite{ho2013more}, and elastic averaging SGD
(EASGD) couples each worker to a center variable by an elastic
force~\cite{zhang2015deep} --- the mechanism ASHE builds on. Recent distributed
optimization methods reduce communication or synchronization overhead through
different exchange and update rules: federated
averaging aggregates client updates after many local
steps~\cite{mcmahan2017communication}, DiLoCo carries this local-SGD idea to language
models, interleaving many inner-optimizer steps with infrequent outer
updates~\cite{douillard2023diloco}, DeMo synchronizes only the fast-moving, compressed
components of the optimizer's momentum~\cite{peng2026decoupled}, AsyncMesh optimizes
data and pipeline parallelism fully asynchronously while exchanging only a sparse
subset of parameters through an EMA~\cite{ajanthan2026asyncmesh}, and HeLoCo adapts
DiLoCo-style local SGD to heterogeneous devices~\cite{asif2026heloco}. What unites
them is that the unit published and averaged is a full model replica, or a sparse or
compressed subset of one, exchanged between workers of identical shape. AsyncMesh
comes closest to ASHE, applying sparse updates stage by stage, but within a fixed,
shape-aligned DP$\times$PP mesh in which every pipeline has the same width and
packing.

\section{Conclusion}
\label{sec:conclusion}
ASHE extends asynchronous elastic averaging from data-parallel training to pipeline
parallelism on heterogeneous clusters. By lowering the unit of elastic averaging from
the whole replica to the stage components a rank owns,
heterogeneous pipeline groups of different widths, packings, and
batch sizes train one model with no cross-group barrier. On a 32-GPU cluster spanning
four GPU generations, ASHE trains on the whole cluster where the mainstream
framework's best configuration uses only 24 of the 32 GPUs, sustains
$1.5$--$1.9\times$ the throughput of
the best-performing distributed training framework baseline for each model at a matched global batch, scales
monotonically as groups are added, and, under an equal time budget,
stays ahead of the evaluated distributed optimization baselines that fit each
model size in training loss from the opening minutes to the end of the budget. Future work includes an adaptive moving rate and extending to
larger models by applying sparse elastic averaging.

\section*{Acknowledgment}
This work was supported by Electronics and Telecommunications Research Institute(ETRI) grant funded by the Korea government [26ZS1100, Development of Large-Scale Parallel Computing Technology for Generative AI].
This work was also supported by the Institute of Information \& Communications Technology Planning \& Evaluation (IITP) grant funded by the Korea government (MSIT) (No. RS-2026-25507654, Development of High-Performance Collective Communication Software for AI Accelerators).

\bibliographystyle{IEEEtran}
\bibliography{ref}

\end{document}